# One Nanomagnet, Four Lattices: Programming the Microwave Response of Artificial Spin Ice

Krishna Begari[1]* and Shiva Kumar Kashimpuram[2]

*[1]School of Sciences (Physics), National Institute of Technology Andhra Pradesh, Tadepalligudem, Andhra Pradesh 534101, India*

*[2]Department of Physics, School of Physical Sciences, Central University of Karnataka, Kalaburagi 585367, India*

*Corresponding author. E-mail: krishnabegari.phy@gmail.com

## Abstract

Microwave nanodevices that can be reconfigured without an external magnetic field are attractive for integrated magnonic technology. We study spin-ice-type arrays built from rhomboid-shaped permalloy nanomagnets (300 nm × 130 nm × 20 nm) using micromagnetic simulations. Four geometrical nanostructures are compared: tilted-square, honeycomb, anisotropic and trihexagonal. The arrays of nanomagnets are designed with an inter-element spacing of about 30 nm. Magnetization reversal is studied in all the nanostructures, and coercive fields between 42 and 56 mT are found. Spin-ice-type configurations are also observed in the remanent states, depending on the arrangement of the rhomboid nanomagnets. These remanent states with different magnetic configurations are obtained by field initialization along -x and +y. Distinct FMR spectra are observed in different remanent states, with frequencies ranging from 3 to 15 GHz. The frequency shift between the two remanent magnetic states is 130-700 MHz with a separation of 30 nm. Inter-element dipolar coupling plays the main role in producing the frequency shift between the two states. These results show a route to programmable, bias-field-free low-power microwave devices.

# I. INTRODUCTION

Magnetization dynamics at GHz frequencies can be employed in a wide range of reprogrammable magnonic and microwave technologies [1–7]. Patterned magnetic nanostructures offer considerable potential for the development of microwave devices operating below 20 GHz. Their dynamic response can be tailored by modifying the geometrical dimensions, magnetic configuration, and dipolar interactions among neighbouring nanomagnets [2,3,8–10]. In conventional approaches, an external magnetic field is often applied to tune the resonance characteristics. However, generating this field requires additional components, which increase the overall device footprint and power requirements. These limitations also create challenges for integrating magnetic devices into compact electronic platforms. Consequently, achieving controllable microwave operation at remanence, without relying on an external magnetic field, is an important step towards compact and energy-efficient integrated magnonic devices.

Artificial spin ice (ASI) consists of an ordered arrangement of elongated nanomagnets, each possessing a single magnetic domain. These magnetic elements interact with one another through the stray fields produced by their neighbouring elements. ASI was originally developed as an experimental system for exploring geometrical frustration, where the magnetic moments of individual nanomagnets can be directly visualized [11]. Subsequently, the scope of ASI research has broadened to include various phenomena such as collective magnetic ordering, the formation of emergent magnetic charges and the design of artificial materials with tailored properties [12–19]. One of the important characteristics of ASI is its ability to exhibit numerous metastable magnetic configurations, with each configuration producing a distinct internal magnetic field distribution. Consequently, modifying the magnetic configuration provides an opportunity to control the spin-wave characteristics of the system. This makes ASI a promising platform for investigating and developing reconfigurable magnonic devices that can operate through different magnetic configurations without the need for an external bias magnetic field [20–24].

The dynamic behaviour of artificial spin ice can be understood through its spin-wave spectra, which reflect the underlying magnetic configurations and the presence of topological defects. Both numerical modelling and experimental studies have established that variations in magnetic microstates and the associated topological defects can modify the resonance frequencies and spectral characteristics of spin waves in ASI systems [25–29]. These findings have opened up several research opportunities, including the interaction and hybridization of spin-wave modes, coupling between different magnetic sublattices, detection of magnetic configurations through remanent-state measurements, and the application of ASI structures in reservoir computing for information processing [30–34]. In addition, nonlinear spin-wave scattering and enhanced interactions between magnons have been observed in these systems, demonstrating their potential for studying complex magnetic dynamics [35–37].

The geometrical design of individual nanomagnets is another important factor governing the magnetic properties of ASI. Recent studies have shown that changes in nanomagnet shape and dimensions can alter their magnetization reversal behaviour and spin-wave excitation characteristics [38–43]. By carefully selecting parameters such as length, width, and geometrical profile, it is possible to modify the magnetic response and resonance behaviour of these structures. Furthermore, alternative lattice geometries, particularly chiral and three-dimensional configurations, provide additional ways to tailor the magnetic interactions and spin-wave dynamics in ASI systems [44–46].

Rhomboid-shaped nanomagnets (RNMs) offer a promising geometry for constructing functional nanomagnetic devices. Their inclined edges introduce geometric asymmetry, which can modify magnetization reversal and the stability of magnetic configurations. Appropriate magnetic-field protocols can establish specific remanent states, a characteristic already exploited in coupled RNM systems to achieve reconfigurable microwave responses without an external bias field [47,48]. Despite these developments, the behaviour of RNMs in artificial spin-ice-like lattices remains relatively unexplored, particularly the influence of lattice geometry on dipolar interactions, magnetization reversal, and spin-wave dynamics. In the present work, micromagnetic simulations are used to investigate single-layer RNM arrays with four distinct spin-ice-type arrangements. The influence of array geometry and inter-element spacing on dipolar interactions is examined by comparing the magnetization reversal processes and corresponding reversal fields under an applied magnetic field. Two distinct magnetic configurations are subsequently established using external-field protocols and examined under remanent conditions to investigate their effects on dipolar interactions and internal-field distributions. The dynamic response is studied by calculating the resonance spectra for different inter-element separations. Changing the separation modifies the dipolar coupling between neighbouring nanomagnets and consequently influences the resonance frequencies and interaction between spin-wave modes. Comparing the spectra of the two remanent configurations reveals the combined effects of magnetic state, array geometry, and inter-element spacing on spin-wave dynamics. The central aim of this study is to determine how the microwave resonance properties of RNM arrays can be tailored through geometrical design, dipolar interactions, and remanent magnetic configurations. The findings may provide useful insights into the development of compact reconfigurable microwave and magnonic devices operating without an external bias magnetic field.

## II. METHODS: Micromagnetic simulations

Micromagnetic modelling was carried out using the Object Oriented Micro Magnetic Framework (OOMMF) [50]. The simulations employed standard magnetic properties of permalloy ($Ni_{80}Fe_{20}$), including a saturation magnetization ($M_S$) = 800 kA/m, an exchange stiffness ($A_{ex}$) = 13 pJ/m and magneto-crystalline anisotropy (K1) = 0. A cubic discretization with cell dimensions of $5 \times 5 \times 5$ $nm^3$ was adopted. This cell size is smaller than the exchange length of permalloy (5.7 nm).

The major hysteresis characteristics were obtained through OOMMF simulations [50,51]. Initially, the magnetization was assigned a random orientation. An in-plane magnetic field was subsequently applied separately along the $x$ and $y$ axes. At every field value, the magnetic system was relaxed to its minimum-energy configuration. The coercivity ($H_{\mathrm{c}}$) was evaluated averaging the magnitudes of the two field values corresponding to the zero crossings of the magnetization component parallel to the applied field. Similarly, the remanence ratio ($M_{\mathrm{r}}/M_S$) was obtained from the magnitude of this magnetization component at zero external field.

The equilibrium remanent configurations and their corresponding dynamic magnetic properties were also examined using OOMMF, which numerically solves the Landau–Lifshitz–Gilbert (LLG) equation. For the dynamic calculations, the Gilbert damping parameter was set to $\alpha = 0.008$. To establish the initial magnetic configurations, each array was exposed to an in-plane magnetic field of approximately 200 mT, applied independently along the $x$ or $y$-axis. After reaching saturation, the external field was switched off, allowing the system to settle into its remanent state. The configuration obtained following initialization along the negative $x$-axis was designated as the A-state, while the configuration produced by initialization along the $y$-axis was labelled the B-state. The dynamic response was then excited by applying a brief magnetic field pulse under zero static bias-field conditions. Finally, the resonance spectra were extracted by performing a Fourier transform of the time-resolved magnetization data.

## III. RESULTS and DISCUSSIONS

### 3.1. Samples

Each array is constructed using rhomboid-shaped nanomagnets (RNMs) with identical dimensions. The dimensions of nanomagnet were length($L$) = 300 nm, the width ($w$) = 130 nm, and the thickness ($t$)= 20 nm. In this study, four types of samples are designed by arranging the nanomagnets in four different geometrical patterns. Based on their arrangements, they are referred to as the tilted-square array (TSA), honeycomb array (HCA), anisotropic array (AA), and trihexagonal array (THA). Figure 1 shows the basic repeating unit (unit cell) corresponding to each of these four structures.

Larger array structures are generated by repeating these basic units several times in a specific pattern. Finite-sized arrays consisting of a limited number of nanomagnets are considered for the micromagnetic simulations with defined periodic boundary condition (PBC). The gap between two neighbouring nanomagnets is defined as the inter-element separation ($s$). To investigate the resonance characteristics, two conditions, $s$ = 30 nm and $s$ = 0, are compared. When $s$ = 30 nm, a 30 nm gap is maintained between neighbouring nanomagnets, whereas at $s$ = 0, there is no gap between them. Comparing these two conditions helps to understand how the separation between nanomagnets influences their magnetic interactions and resonance characteristics. However, for the magnetization reversal study, array structures are considered in which the nanomagnets are arranged with an approximate gap of 30 nm between nearest neighbours. This separation is used to investigate the dipolar magnetic interactions that develop between them.

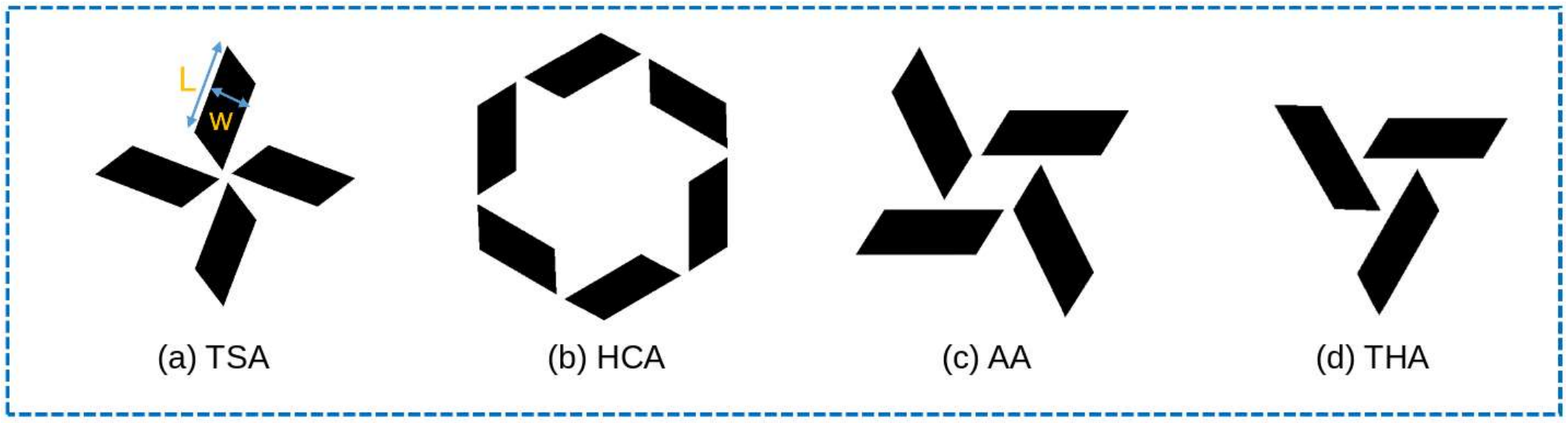

Fig. 1. Unit cells of the four arrays: (a) tilted-square (TSA), (b) honeycomb (HCA), (c) anisotropic (AA) and (d) trihexagonal (THA). The length $L$ and width $w$ of the rhomboid nanomagnets are marked in (a). In the simulated honeycomb array, one set of elements lies along the horizontal direction.

### 3.2. Magnetization reversal

Figure 2 compares the hysteresis loops of the arrays designed with four different geometrical arrangements. These loops were obtained by applying an external magnetic field along two mutually perpendicular directions $x$ and $y$. The coercive field required to change the magnetization direction in each array and the remanence values remaining after removing the external magnetic field are presented in Table 1. The hysteresis loops corresponding to all the samples exhibit similar symmetry with respect to the origin. This means that their magnetization behaviour shows similar characteristics when positive and negative magnetic fields are applied. Furthermore, when an external magnetic field of 200 mT is applied to each array, the magnetization reaches at least 97% of its maximum value, called saturation magnetization. This indicates that a magnetic field of 200 mT is sufficient to bring the samples almost completely into the saturation state. Therefore, the required initial magnetic configurations can be established using this magnetic field, and the desired remanent states can subsequently be obtained by removing the external field. When each hysteresis loop is examined, two different types of magnetization changes can be observed. First, near the end regions of the nanomagnets, the magnetization direction changes gradually. This change occurs smoothly and in a reversible manner. This is known as reversible magnetization rotation. Second, at certain magnetic field values, several nanomagnets rapidly change their magnetization direction either simultaneously or within a very narrow field range. As a result, sudden and steep changes appear in the hysteresis loop. These are known as steep jumps. In other words, these two features observed in the hysteresis loops represent two different processes in nanomagnets that gradual rotation of magnetization and the rapid reversal of its direction.

The remanence value mainly depends on the directions along which the long axes of the nanomagnets in the array are arranged. When the HCA and THA structures are considered, the nanomagnets are arranged along three different directions. The angle between these directions is 60°. When an equal number of ideal Ising moments are assumed along each direction, the remanence obtained after removing the field from saturation depends on the field direction. When the applied field is parallel to one of the long axes of the nanomagnets, the remanence value is 0.67. When the same field is applied perpendicular to that axis, this value decreases to 0.58. These theoretical values are very close to the values of 0.63 - 0.68 obtained from micromagnetic simulations. On the other hand, in the TSA structure, the nanomagnets are arranged along two different directions that are at nearly 90° to each other. Due to this arrangement, the remanence value was found to be the same, 0.58, along both the $x$ and $y$ directions. This indicates that the TSA structure has similar geometrical characteristics along both directions.

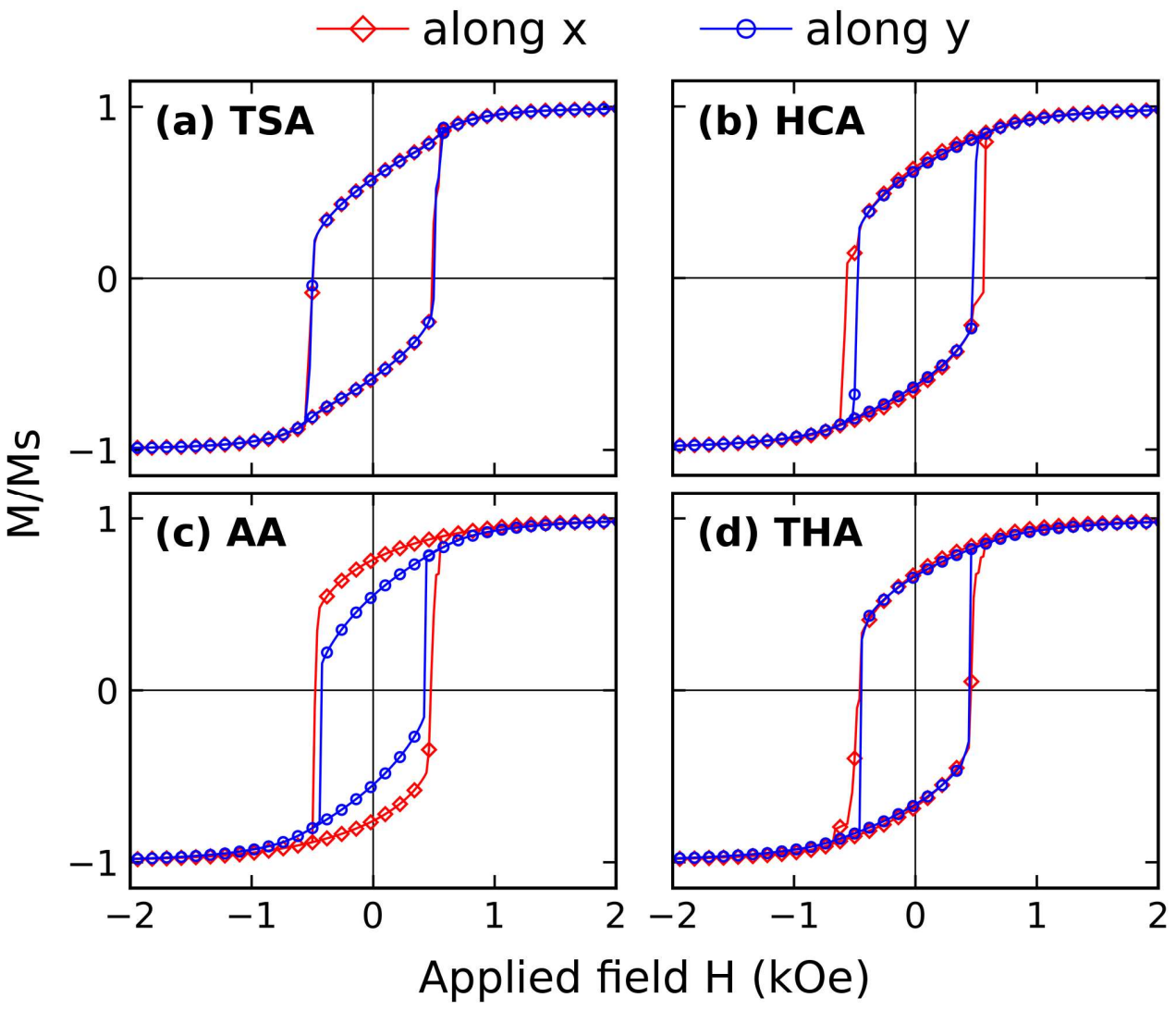

Fig. 2. Simulated hysteresis loops with the field along $x$ (red diamonds) and along $y$ (blue circles) for (a) TSA, (b) HCA, (c) AA and (d) THA.

Table 1. Coercive field and normalized remanence obtained from the loops of Fig. 2.

| Array | Hc (mT) along x | Hc (mT) along y | $M_r/M_S$ for A | $M_r/M_S$ for B |
| --- | --- | --- | --- | --- |
| TSA | 49.1 | 50.0 | 0.58 | 0.58 |
| HCA | 56.3 | 47.4 | 0.65 | 0.63 |
| AA | 47.6 | 42.3 | 0.76 | 0.55 |
| THA | 45.7 | 44.5 | 0.68 | 0.66 |

However, clear in-plane magnetic anisotropy is observed in the AA structure. In this structure, the remanence value is 0.76 along the $x$-direction, whereas it is 0.55 along the $y$-direction. Similarly, the coercive field required to change the magnetization direction is also higher along the $x$-direction. This means that different magnetization reversal behaviours can be obtained in the same array structure by applying the external magnetic field along different directions. Although the remanence values along the $x$ and $y$ directions are nearly equal in the HCA structure, a difference of 9 mT is observed between their coercive fields. This indicates that the sequence in which the nanomagnets undergo switching during magnetization reversal also influences the coercive field. Therefore, the switching field value cannot be explained only on the basis of the remanence projection. When the four array structures are compared, the highest coercive field of 56.3 mT is observed in the HCA along the $x$ direction. In contrast, the lowest coercive field of 42.3 mT is observed in the AA along the $y$ direction.

### 3.3. Remanent states

Figure 3 shows the A- and B-remanent configurations obtained for the TSA, HCA, AA and THA geometries. Within each nanomagnet, the magnetization is predominantly aligned along its long axis, while its orientation is determined by the direction of the field used to establish the initial magnetic state. As a result, the A- and B-states exhibit distinct head-to-tail arrangements at the vertices. These different configurations consequently lead to changes in the dipolar field distribution within the individual nanomagnets. The contrast in the dipolar fields among neighbouring elements becomes more pronounced when the separation is reduced to $s = 0$ compared with $s = 30$ nm. The blue and red colours indicate opposite signs of the magnetization component along the x-direction in Fig 3. In the A-state, all nanomagnets exhibit nearly the same sign of this component. In contrast, in the B-state, the magnetization directions of some nanomagnets are reversed. Thus, although the geometrical arrangement remains identical in both states, their magnetic ordering differs. **TSA:** Four nanomagnets meet at each inner vertex in the TSA structure. In the A state, they follow the spin-ice rule, in which two magnetic moments point towards the vertex and the other two point away from it (2-in/2-out). In the B state, the nearly vertical nanomagnets reverse their magnetization directions. At each vertex, one of these moments points inward while the other points outward. Consequently, the 2-in/2-out configuration is maintained, whereas the direction of the net vertex moment changes. **HCA:** Three nanomagnets meet at each inner vertex in the HCA structure, resulting in a non-zero net magnetic charge at every vertex. In the A state, the 2-out/1-in and 2-in/1-out configurations appear alternately across the two sublattices of the honeycomb lattice. In the B state, the magnetization direction of one of the three nanomagnet orientations is reversed. As a result, each 2-out/1-in vertex changes into a 2-in/1-out vertex and vice versa. **AA:** Each inner vertex in the AA structure connects two horizontal nanomagnets and two inclined nanomagnets. In the A state, their arrangement follows the 2-in/2-out configuration. In the B state, all horizontal nanomagnets reverse their magnetization directions. Nevertheless, the 2-in/2-out configuration remains unchanged. **THA:** In the THA structure, state A exhibits a 2-in/1-out configuration, with nanomagnet pointing outward. In the B state, both the horizontal nanomagnet and one of the inclined nanomagnets reverse their magnetization directions. Consequently, the 2-in/1-out configuration is preserved at the vertex, but the outward-pointing magnetic moment shifts from the horizontal nanomagnet to an inclined nanomagnet.

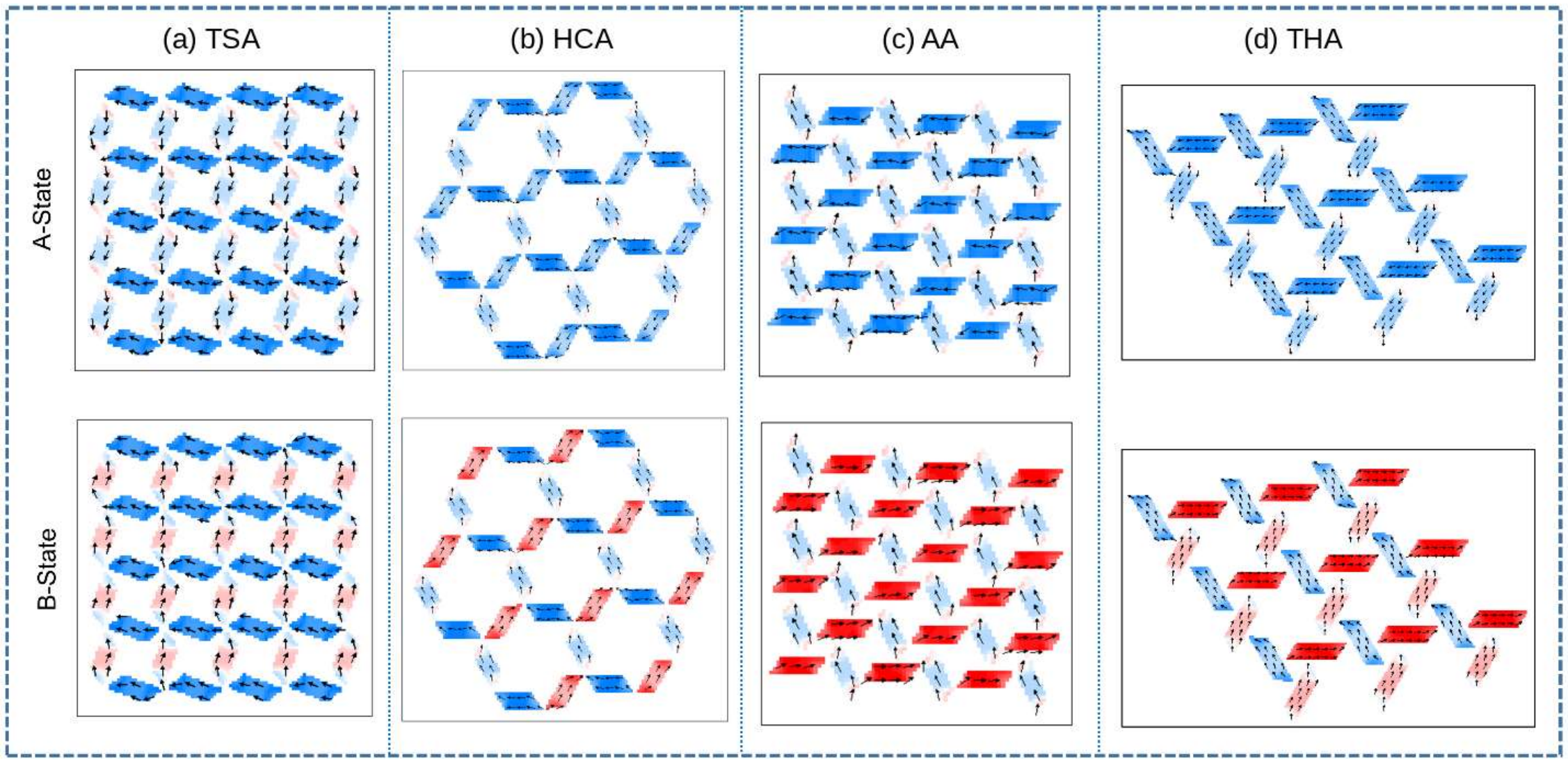

Fig. 3. Simulated remanent magnetization of (a) TSA, (b) HCA, (c) AA and (d) THA in the A-state (top row) and B-state (bottom row). Arrows and colours indicate the local magnetization direction.

### 3.4. Magnetization dynamics and microwave properties at H = 0

Figure 4 shows the ferromagnetic resonance spectra of the A and B magnetic states for the four types of array structures: TSA, HCA, AA and THA. By examining these spectra, we can identify the frequencies at which the nanomagnets in each structure respond most strongly. In this study, the resonances are mainly observed in the frequency range of 3 - 15 GHz. In the TSA structure with $s = 30$ nm, two main resonance modes appear near 6.3 and 7.8 GHz. No significant change in the frequencies of these modes is observed when the A and B states are compared. Several resonance modes are observed in the HCA and AA structures within the range of approximately 6–10 GHz. However, when the magnetic configuration changes from the A-state to the B-state, the intensities of these modes change even though their frequencies remain nearly unchanged. A clear difference between the A and B states is observed in the THA structure. In the B-state, two strong absorption dips appear near 7.0 and 9.6 GHz, whereas in the A-state, the dip near 8.7 GHz is the dominant feature with frequency shift 900 MHz. This indicates that changing the initial magnetic configuration from the A-state to the B-state significantly modifies the shape of the resonance spectrum in the THA structure. Nevertheless, when all the array structures are considered at $S = 30$ nm, the actual shifts in the resonance frequencies are very small. This is evident from the $\Delta f$ values listed in Table 2.

When the gaps between the nanomagnets are completely removed and the nanomagnets are arranged in direct contact with one another, noticeable changes occur in the resonance spectra. In this configuration, the differences in resonance frequencies reach 200 MHz for TSA, 220 MHz for HCA, 130 MHz for THA and 700 MHz for AA. Among these four structures, AA exhibits the largest frequency shift. In particular, three distinct absorption dips appear in the B state of the AA structure at 6.0, 7.6 and 8.3 GHz. In contrast, only one dominant dip is observed near 8.3 GHz in the A state. These changes in resonance behaviour can be attributed mainly to the enhanced dipolar magnetic interactions between the nanomagnets that are in direct contact with each other. As this interaction becomes stronger, the local effective magnetic field acting on an individual nanomagnet becomes more strongly dependent on the magnetic moment orientations of its neighbouring nanomagnets. Consequently, a change in the relative orientations of neighbouring magnetic moments modifies the effective field acting on the nanomagnets, leading to changes in the resonance frequencies and other spectral features.

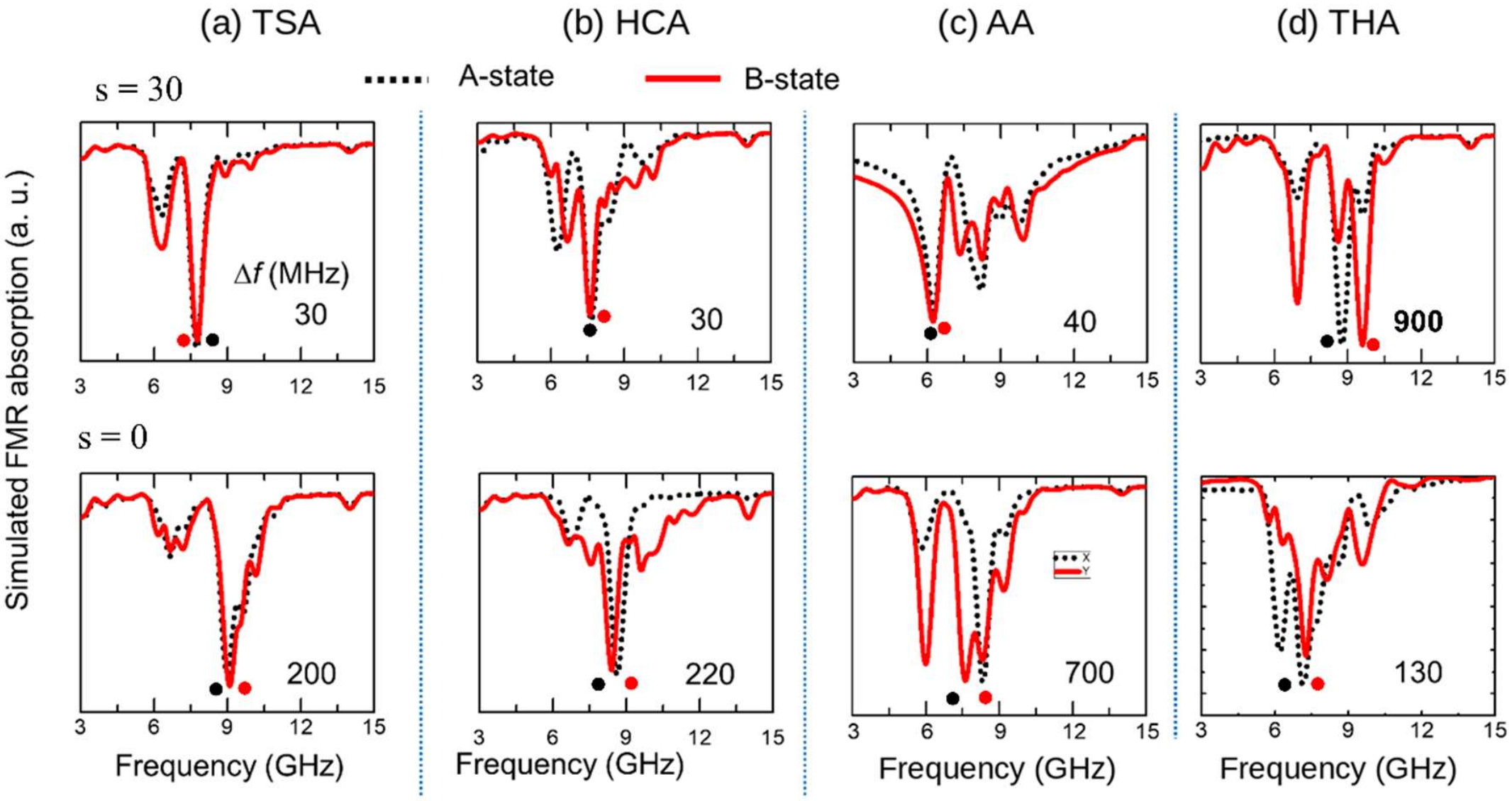

Fig. 4. Simulated zero-bias ferromagnetic resonance spectra of (a) TSA, (b) HCA, (c) AA and (d) THA for $s = 30$ nm (top row) and $s = 0$ (bottom row). Dotted black lines: A-state; solid red lines: B-state. The number in each panel is $\Delta f$ in MHz.

Table 2. Frequency shift $\Delta f$ between the two remanent states.

| **Array** | **$\Delta f$ at s = 30 nm (MHz)** | **$\Delta f$ at $s = 0$ (MHz)** |
| --- | --- | --- |
| TSA | 30 | 200 |
| HCA | 30 | 220 |
| AA | 40 | 700 |
| THA | 900 | 130 |

## IV. FUTURE WORK

Several questions remain open for future work. A natural next step is to simulate ferromagnetic resonance under a swept field, so that each mode can be tracked from saturation through magnetization reversal and compared directly with the features of the hysteresis loops. Mapping the local amplitude and phase of the modes will show where in the array each resonance originates. We also plan to vary the thickness, to consider separations between those studied here, and to include edge roughness and lithographic disorder, since real samples will depart from the ideal geometry. Microstates in which only some of the elements have switched deserve particular attention, because they may provide more than two programmable levels. On the experimental side, arrays patterned by electron-beam lithography and measured by broadband vector-network-analyser spectroscopy would provide a direct test of these predictions and show whether such structures are suitable for tunable filters and neuromorphic hardware.

## V. CONCLUSIONS

Micromagnetic simulations were performed to investigate the magnetization reversal and microwave response of spin-ice-type arrays composed of rhomboid-shaped permalloy nanomagnets. The results demonstrate that the geometrical arrangement of the nanomagnets plays an important role in determining their magnetic properties, with coercive fields varying between 42 and 56 mT and remanence values ranging from 0.55 to 0.76 for an inter-element separation of approximately 30 nm. Among the four configurations, the anisotropic array exhibits the greatest sensitivity to the direction of the applied magnetic field, while the tilted-square array displays nearly identical magnetic behaviour along the $x$ and $y$ directions. Furthermore, applying the initializing field along either the $x$ or $y$ direction produces two distinguishable remanent configurations, each exhibiting a characteristic zero-field resonance response within the 3–15 GHz frequency range. The resonance-frequency difference between these configurations increases considerably from 15–40 MHz at $s$ = 30 nm to 130–700 MHz when the separation is reduced to zero, highlighting the significant influence of dipolar interactions on the dynamic magnetic behaviour. These findings suggest that rhomboid-based artificial spin-ice structures could provide a useful platform for developing bias-field-free microwave devices with reconfigurable resonance characteristics.

## CRediT authorship contribution statement

Krishna Begari: Conceptualization, Methodology, Investigation, Visualization, original draft, Writing – review & editing.

Shiva Kumar Kashimpuram: Formal data Analysis, Python post processing

## Declaration of competing interest

The authors confirm that there are no financial conflicts of interest or personal associations that could have influenced the research presented in this manuscript.

## Data availability

The data that support the findings of this study are available from the corresponding author on reasonable request.

## Acknowledgments

KB thanks the National Institute of Technology Andhra Pradesh and SKK thanks to Central University of Karnataka.